\documentclass[%
 reprint,
superscriptaddress,
 amsmath,amssymb,
 aps,
 prl,
 nobalancelastpage
]{revtex4-2}

\usepackage{graphicx}
\usepackage{subfig}
\usepackage{dcolumn}
\usepackage{bm}
\usepackage{color}
\usepackage{hyperref}

\newcommand\cd{\mathrm{d}}

\newcommand\ce{\mathrm{e}}
\newcommand\ci{\mathrm{i}}
\newcommand\half{\frac{1}{2}}
\newcommand\thalf{\textstyle{\half}}

\DeclareMathOperator*{\argmax}{arg\,max}  

\begin{document}
\title{Asymmetric states in axisymmetric corrugated pipe flow}

\author{Xuerao He}
\author{Kengo Deguchi}%
\email{kengo.deguchi@monash.edu}
\affiliation{%
 School of Mathematics, Monash University, Clayton, VIC 3800, Australia
}%
\author{Hugh M. Blackburn}
\affiliation{Department of Mechanical and Aerospace Engineering, Monash University, Clayton, VIC 3800, Australia}

\date{\today}

\begin{abstract}
Despite more than a century of research on the transition to turbulence in pipe flow, the effects of imperfections in the cylindrical wall remain largely unknown.
By introducing simple axisymmetric wall undulations within spectral-element direct numerical simulations, we find that the system can support bistable states, one of which exhibits strong cross-sectional asymmetry. 
Two typical transition pathways to the asymmetric state are identified, both of which are underpinned by unstable non-trivial steady states.
The discovery of states and transitions absent in smooth pipe flow may inspire future engineering flow control strategies and advance our understanding of biological flows.
\end{abstract}

\maketitle



Pipe flow is a canonical paradigm for shear flow transition, in which Osborne Reynolds first recognized the distinction between laminar and turbulent flow states \cite{reynolds1883}. 
In smooth-walled pipe flow, attempts to explain the laminar-turbulent transition through the evolution of infinitesimal perturbations (i.e.\ linear stability analysis) have proved unsuccessful. 
Recent significant progress in understanding the transition \cite{eckhardt2007,mullin2011,avila2023} has therefore relied heavily on dynamical systems theory, which provides a systematic framework for analyzing finite-amplitude perturbations. 
Unstable solutions known as exact coherent structures (ECSs) play key roles in explaining the transition process \cite{kerswell2005recent,Lozar2012} and capturing underlying turbulent structures such as streaks 
\cite{faisst2003,wedin2004exact,hof2004,pringle2007} and puffs \cite{avila2013}.


On the other hand, perfectly smooth cylindrical pipes are an idealization that is rarely realized in practice, and the consideration of imperfections further complicates the transition problem. 
In engineering applications, wall roughness is commonly taken into account using the Moody diagram \cite{moody1944}, which incorporates the pioneering measurements of Nikuradse \cite{nikuradse1950}.
The transitional regime represented in the diagram has only recently been revisited experimentally by \cite{cerbus2024}, although the detailed flow structures and underlying dynamics have yet to be elucidated.  
%
%
%
Surface imperfections are also important in biological and medical applications.  For example, blood vessels are inherently non-ideal conduits whose walls may exhibit geometric irregularities, compliance, or localized constrictions, all of which may strongly influence flow stability and transition \cite{sherwin2005,xu2020,peng2024}.

This Letter presents the first attempt to extend dynamical systems theory analysis of pipe flow transition by relaxing the assumption of a perfectly cylindrical pipe geometry. 
Several studies have reported linear instability in imperfect pipe flows \cite{lahbabi1986,cotrell2008,2011Stability}. 
However, the expectation that a small perturbation opens a single pathway to turbulence is, as we shall show, an oversimplification.




We focus on pipes with axisymmetric corrugations, which constitute a relatively simple class of imperfections but are nevertheless important in applications. 
Direct numerical simulations (DNS) of the Navier--Stokes equations 
\begin{eqnarray}
(\partial_t+\bm{u\!\cdot\!\nabla})\bm{u}=-\bm{\nabla} p+Re^{-1}\nabla^2\bm{u}+Q\mathbf{e}_z,~\bm{\nabla\!\cdot\!u}=0,
\end{eqnarray}
are performed using a spectral element--Fourier solver \cite{blackburn2019semtex}. In cylindrical coordinates $(r,\theta,z)$, the pipe wall is defined by $r=R(z)=1+\delta \cos(2\pi z)$. That is, the wall geometry is axisymmetric and periodic in the axial direction.
The period of the wall undulation is set to unity in our coordinate system, in which the mean pipe radius is used as the characteristic length scale.
A periodicity of $L=12$ in the $z$-direction is imposed on the velocity field $\bm{u}=u\mathbf{e}_r+v\mathbf{e}_{\theta}+w\mathbf{e}_z$ and the pressure field $p$. 
The flow is driven by an imposed constant axial pressure gradient $Q=-4/Re$, where $Re$ is the nominal Reynolds number. 
The laminar base flow can be obtained by enforcing axisymmetry during time integration. 
Removing the symmetry constraint in the DNS allows a turbulent state to be sustained, and \cite{saha2015} compared the resulting statistics with the experimental results of Nikuradse.

\begin{figure}
    \centering
    \includegraphics[height=3.7cm]{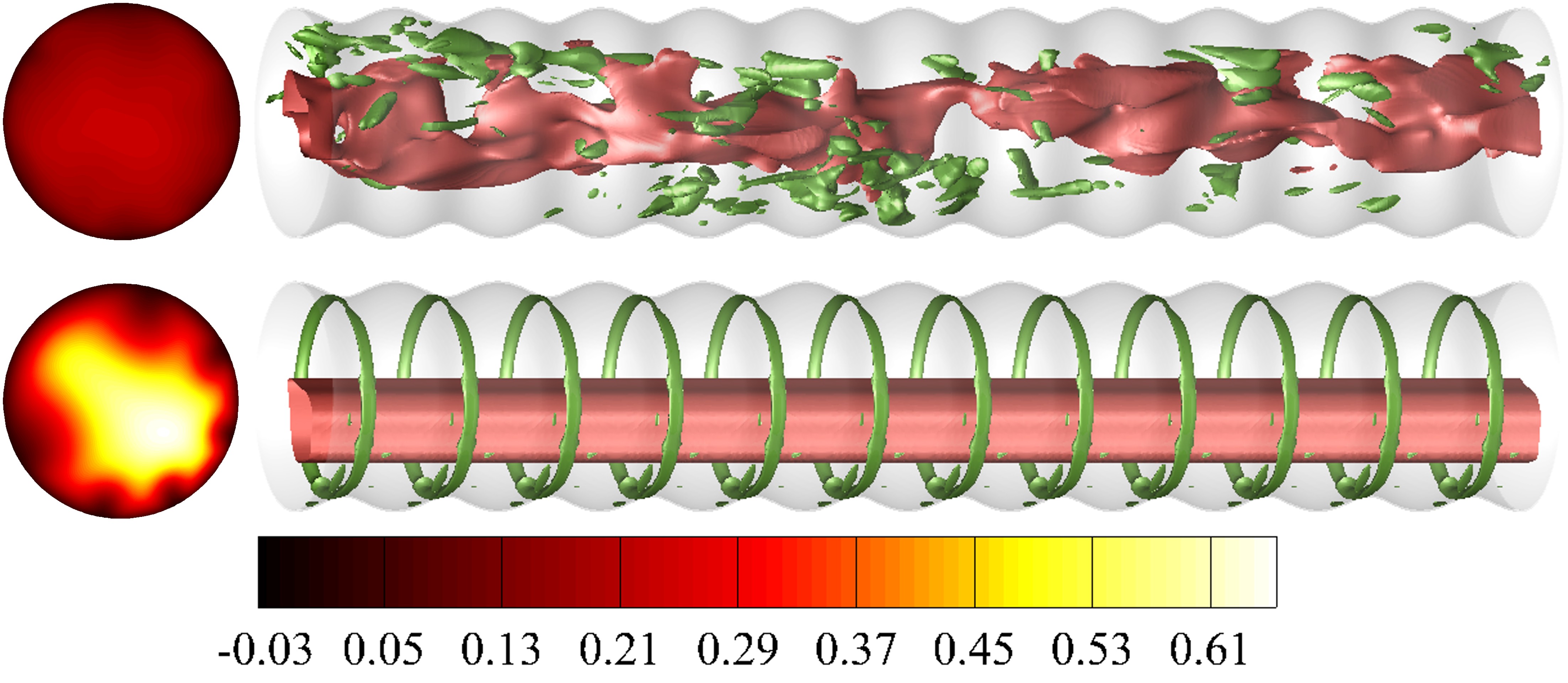}
    \put(-253,97){(a)}
     \put(-253,55){(b)}
    \caption{
    Snapshot visualized using the 85\% maximum of $w$ (red isosurface) and 40\% maximum of $|u|$ (green isosurface). The colormap shows the $z$-averaged value of $w$ over $r\in [0,1-\delta]$. (a) RT state, (b) AC state. 
    %
    }
    \label{fig:3Dplot}
\end{figure}

Throughout the paper, we choose the parameters $Re=7000$ and $\delta=0.07$. 
We first carried out several DNS, initialized with white-noise perturbations of varying amplitudes, as test runs. These runs converged to two distinct statistically steady states: the first is a regular turbulent (RT) state (Fig.~\ref{fig:3Dplot}a), similar to that observed previously \cite{saha2015}, while the second is an asymmetric chaotic (AC) state (Fig.~\ref{fig:3Dplot}b). The naming of the latter is evident from the figure: it exhibits a strong asymmetry in the flow structure.


\begin{figure}
    \centering
    \includegraphics[height=5.1cm]{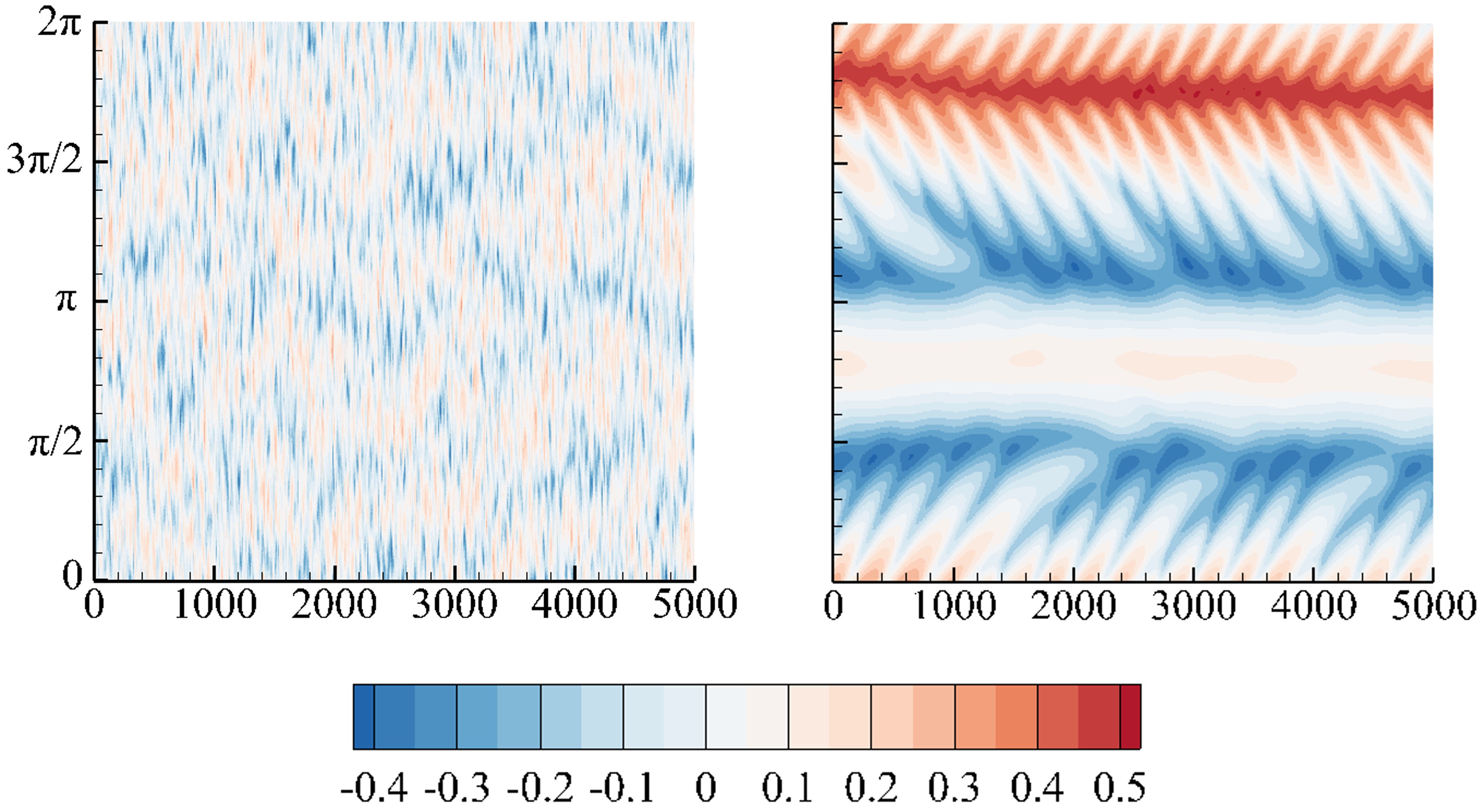}
    \put(-272,135){(a)}
     \put(-195,25){$t$}
     \put(-265,85){$\theta$}
     \put(-62,25){$t$}
     \put(-132,135){(b)}
    \caption{\label{fig.alpha}
        The degree of asymmetry $\alpha$ defined in Eq. (\ref{alpha}) at the section $z=0$.
    %
 (a) RT state; (b) AC state.
 }
    \label{fig:2Dplot}
\end{figure}
As seen in Fig.~\ref{fig:3Dplot}b, the structure of the AC state is nearly uniform in the streamwise direction, except in the immediate vicinity of the wall. 
The asymmetry that emerges near the pipe center is maintained with remarkable temporal stability. 
Figs.~\ref{fig:2Dplot}\,a,\,b compare the temporal evolution of the degree of asymmetry \cite{escudier2009} 
\begin{eqnarray}
\alpha(\theta,z,t)=\frac{\int^R_0(w-\overline{w})\,r\cd r}{\int^R_0\overline{w}\,r\cd r},~~~\overline{w}=\frac{1}{2\pi}\int^{2\pi}_0w\,\cd\theta\label{alpha}
\end{eqnarray}
 for the RT and AC states. 
To discount the possibility of a numerical artifact associated with the computational mesh, we repeated the computation after applying arbitrary azimuthal shifts to the velocity fields; however, the conclusion remained unchanged. In addition, the spatiotemporal resolution was confirmed to be more than sufficient, with the maximum azimuthal Fourier mode number set to $M=35$.

The simplest mechanism by which asymmetry may arise is the linear instability of the base flow  \cite{2011Stability}. However, among the identified modal instabilities for azimuthal wavenumbers $m=2,3,...,11$, 
none exhibits strong asymmetry, in contrast to Fig.~\ref{fig:3Dplot}b, where the $m=1$ mode is clearly pronounced.
Therefore, we hypothesize that the transition to the AC state may involve a subharmonic instability of a nonlinear state generated by the linear instability. To test this hypothesis, we performed a two-step DNS: (i) we first enforced sixfold azimuthal symmetry and evolved the flow from the eigenmode perturbation of $O(10^{-8})$ until saturation; and (ii) we then removed the symmetry constraint.

    %
\begin{figure}
    \centering
    \includegraphics[height=5cm]{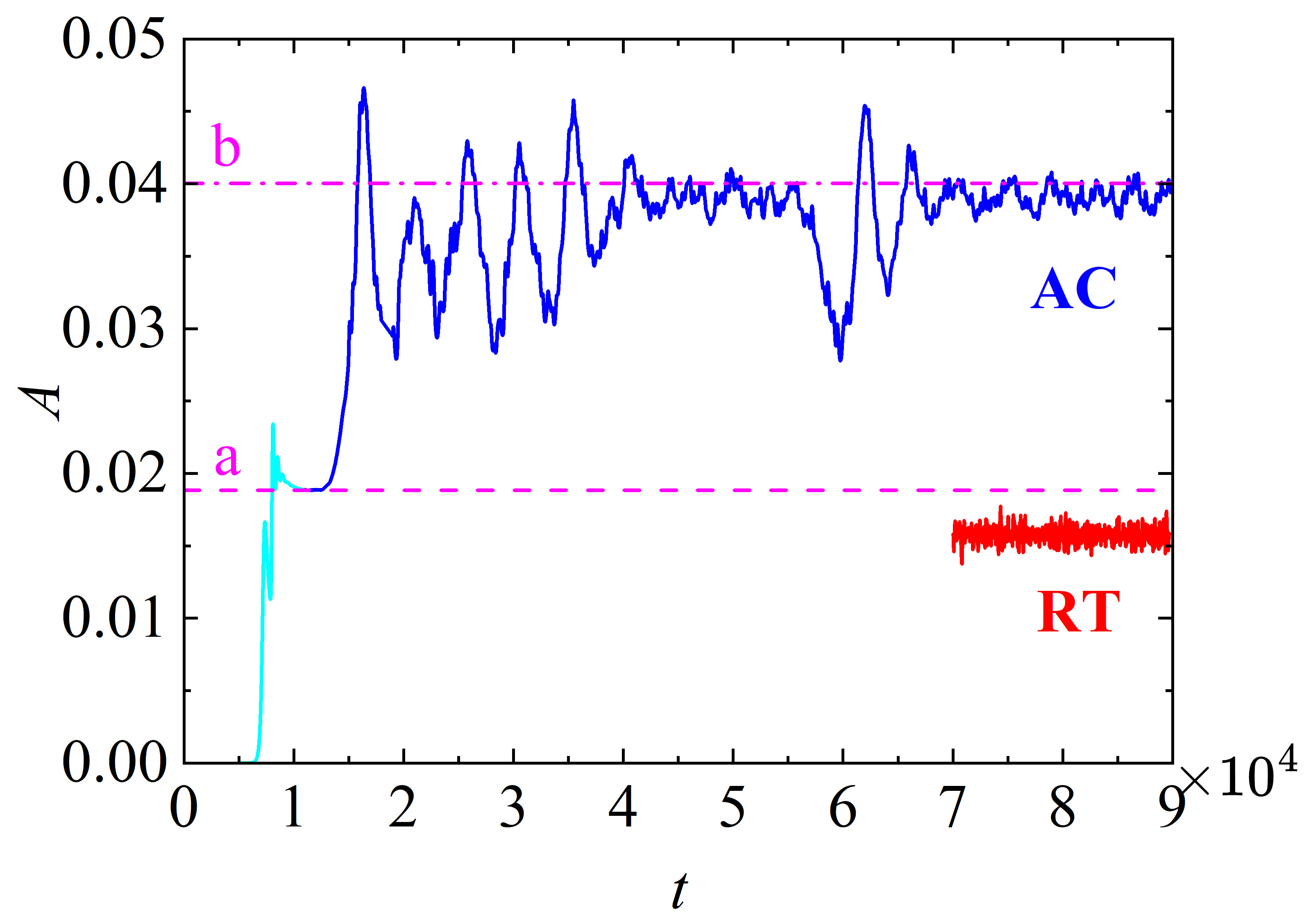}
    \caption{Transition path from the axisymmetric base state to the AC state obtained via the two-step DNS procedure. 
    The cyan curve corresponds to step (i), and the blue curve to step (ii). The magenta dashed and dot-dashed lines correspond to the sixfold and asymmetric ECS, respectively, shown in panels (a) and (b) in Fig.~\ref{fig.sfd}. The red curve shows the statistically converged RT state. 
    }
    \label{fig.sixfoldDNS}
\end{figure}
\begin{figure}
    \centering
    \subfloat{\label{fig.6fold3D}
    \includegraphics[height=2cm]{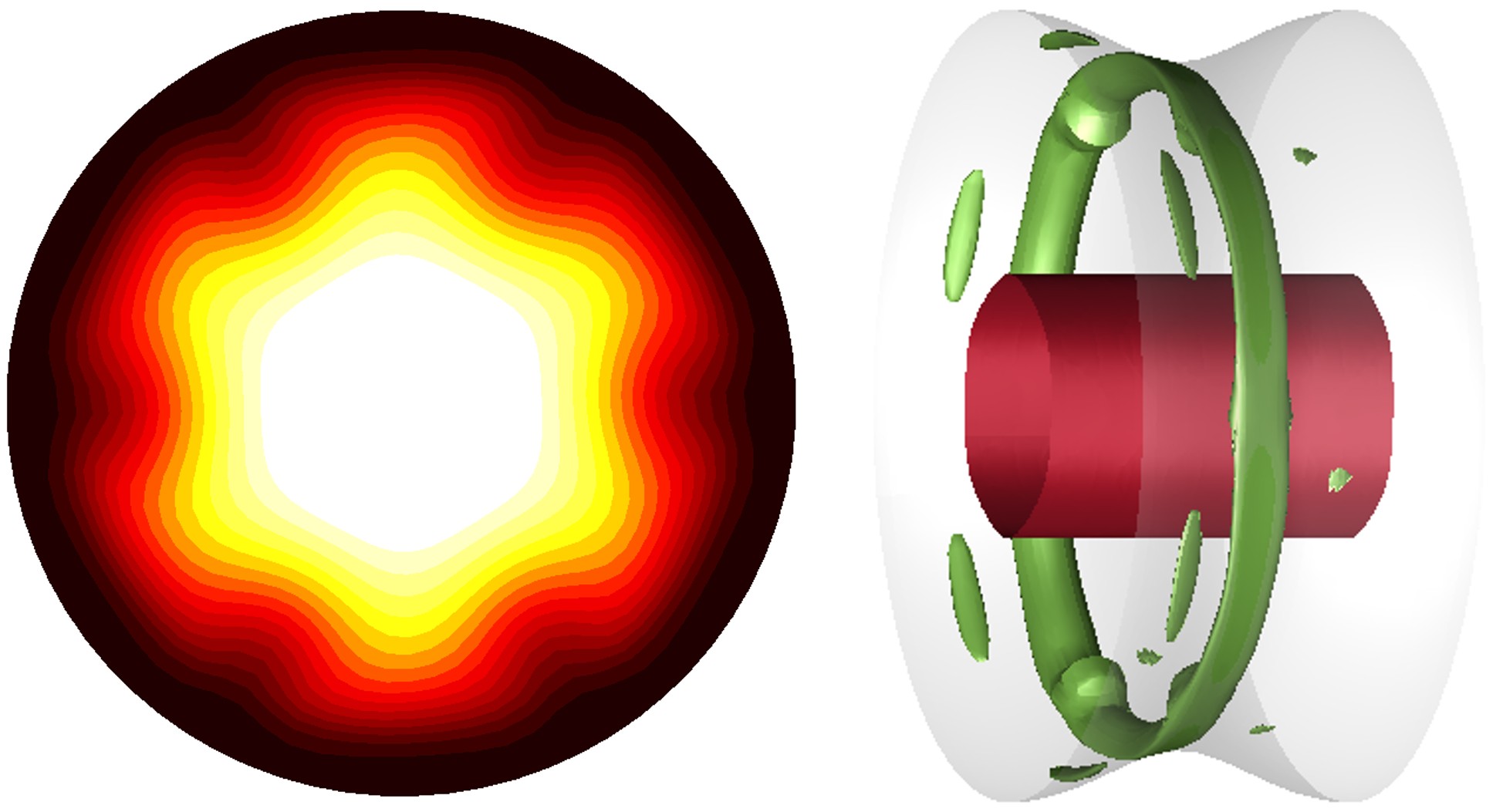}}
     \put(-110,50){(a)}
    \hspace{0pt}
        \subfloat{\label{fig.sfd3D}
    \includegraphics[height=2cm]{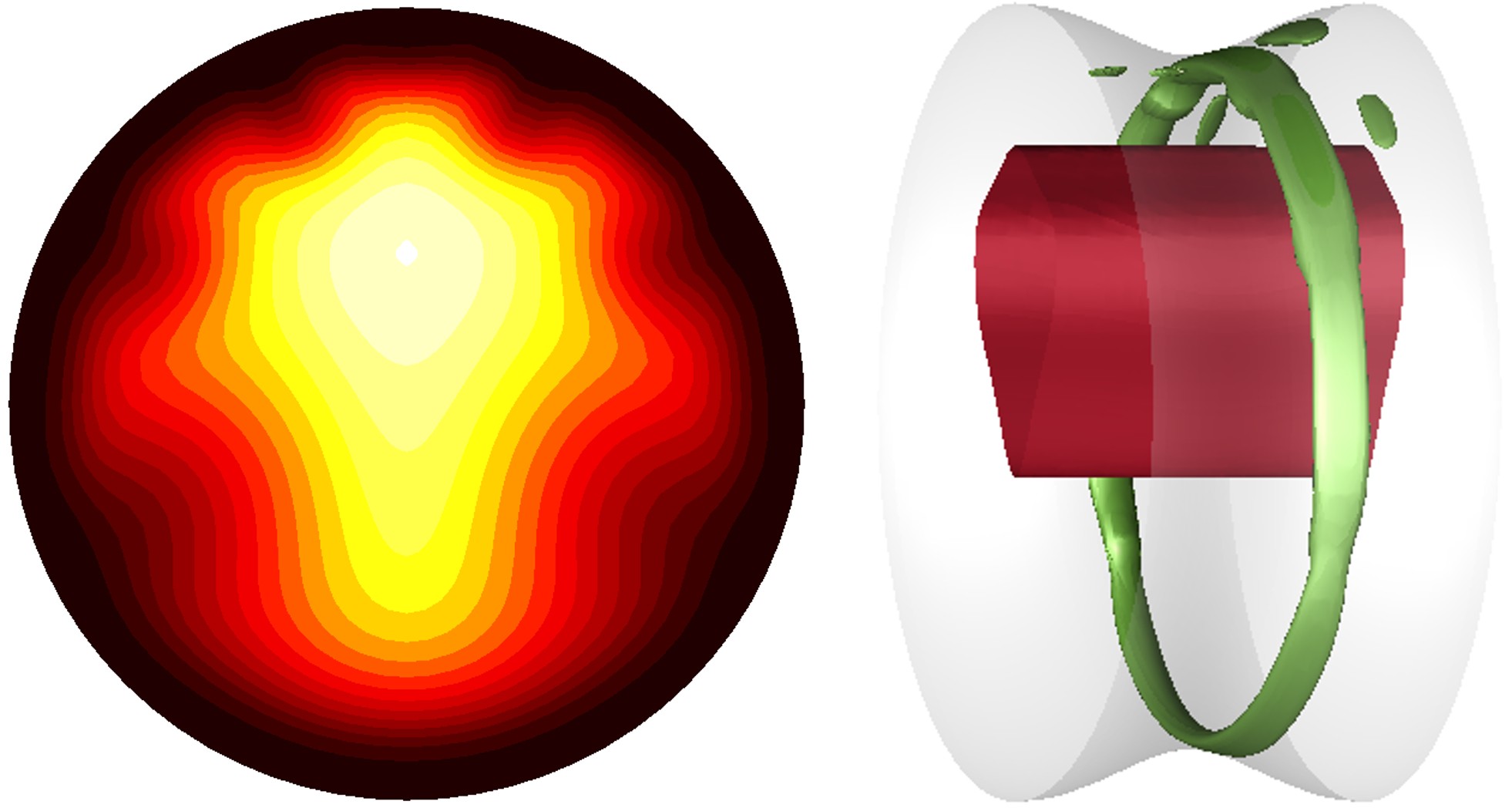}}
     \put(-110,50){(b)}
    \hspace{20pt}
     \subfloat{\label{fig.edgesfd2}
    \includegraphics[height=1.4cm]{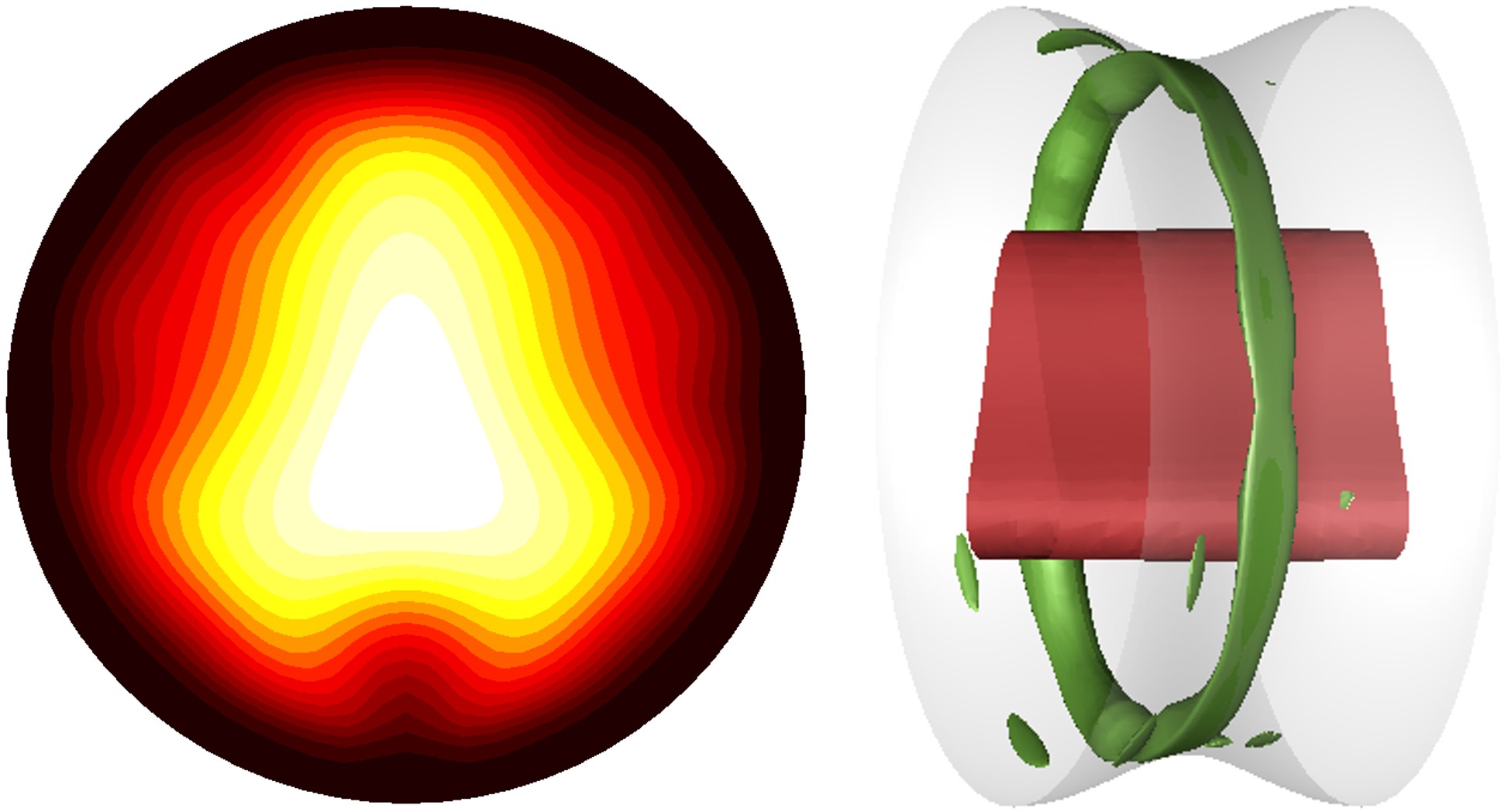}}
    \put(-80,35){(c)}
        \hspace{0pt}
     \subfloat{\label{fig.edgesfd3}
    \includegraphics[height=1.4cm]{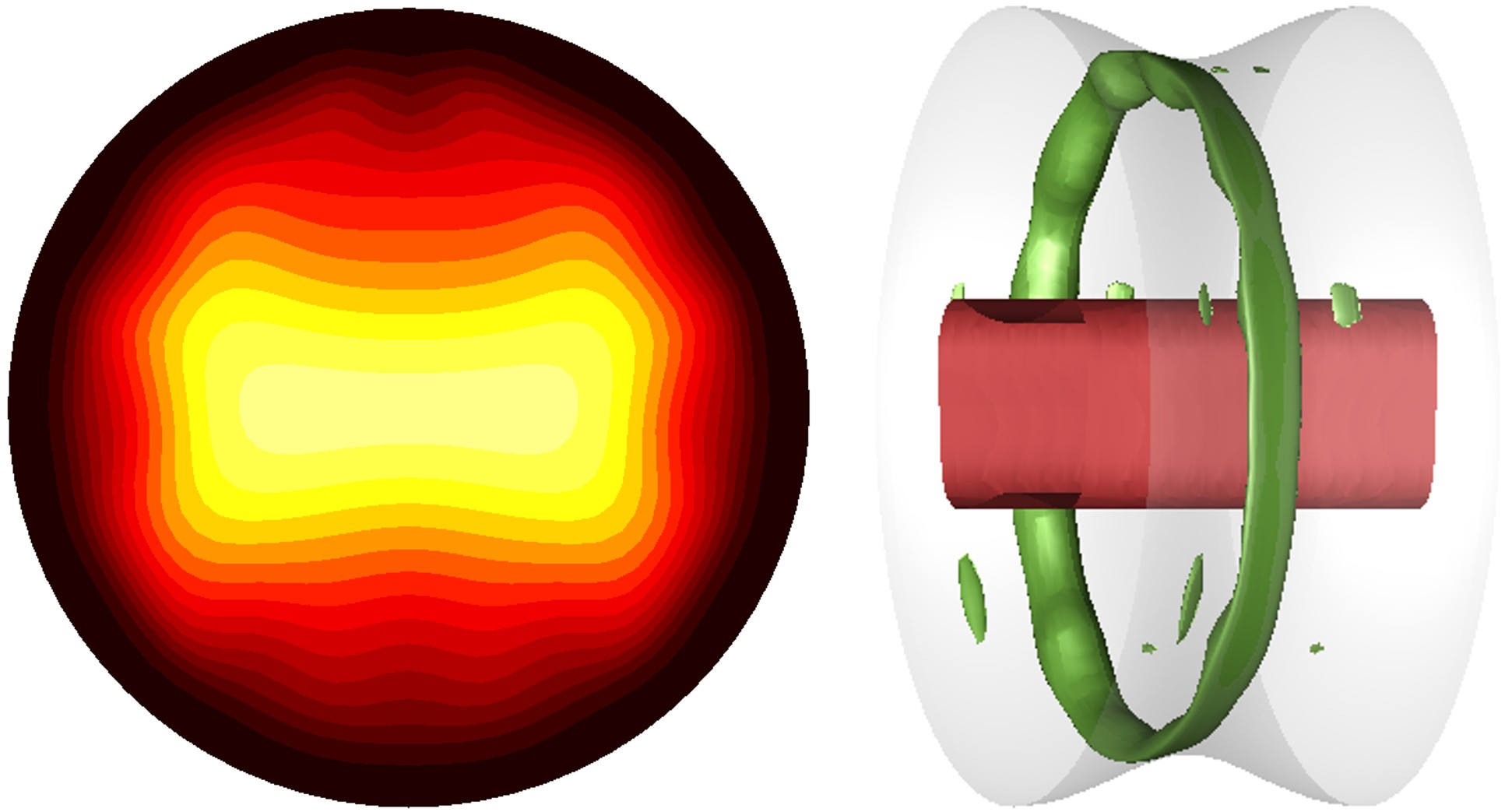}}
    \put(-80,35){(d)}
            \hspace{0pt}
     \subfloat{\label{fig.edgesfd4}
    \includegraphics[height=1.4cm]{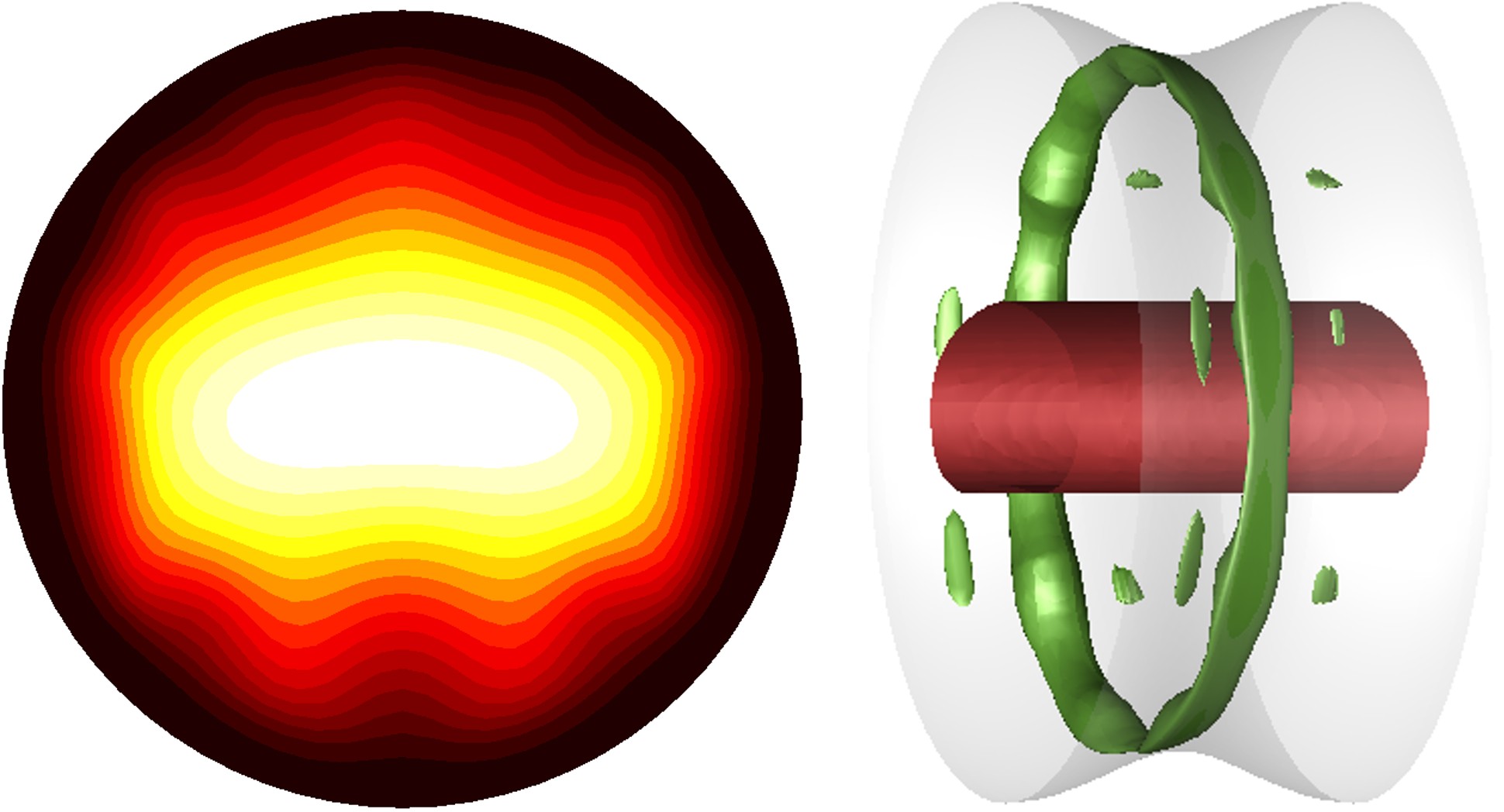}}
    \put(-80,35){(e)}
    \caption{Steady states obtained using the SFD. 
    The same format as in Fig.~\ref{fig:3Dplot}, but only $z\in [0,1]$ is shown. Panels (a) and (b) show the sixfold symmetric and asymmetric ECS shown in Fig.~\ref{fig.sixfoldDNS}, respectively. (c–e) ECSs embedded in the edge state shown in Fig.~\ref{fig:Edge}. 
     }
    \label{fig.sfd}
\end{figure}

Fig.~\ref{fig.sixfoldDNS} shows the evolution of the perturbation amplitude $A=[\sum_{m=1}^M E_m]^{1/2}$, where $E_m$ is the kinetic energy density of a non-axisymmetric flow mode 
\begin{eqnarray}
E_m=\textstyle\int_0^L  \int_0^R \thalf \widehat{\bm{u}}_m\bm{\cdot}\widehat{\bm{u}}_m^* \,r\,\cd r  \cd z \Big/ \int_0^L  \int_0^R r\,\cd r  \cd z,\label{energy}
\end{eqnarray}
defined via the Fourier expansion $\bm{u}=\sum_{m=-M}^M\widehat{\bm{u}}_m\ce^{\ci m\theta}$. 
The base state has $A=0$. 
In step (i), the flow appears to converge to the sixfold steady state shown in Fig.~\ref{fig.sfd}a. 
This figure only shows the flow field over $z\in [0,1]$, as it exhibits a unit-cell symmetry
\begin{eqnarray}
\bm{u}(r,\theta,z,t)=\bm{u}(r,\theta,z+1,t).\label{UCS}
\end{eqnarray}
In step (ii), the flow undergoes a long transient during which an $m=1$ asymmetry develops, eventually reaching the AC state. Therefore, the sixfold state is indeed subharmonically unstable.
%

\begin{figure}
    \centering
    \includegraphics[height=4.3cm]{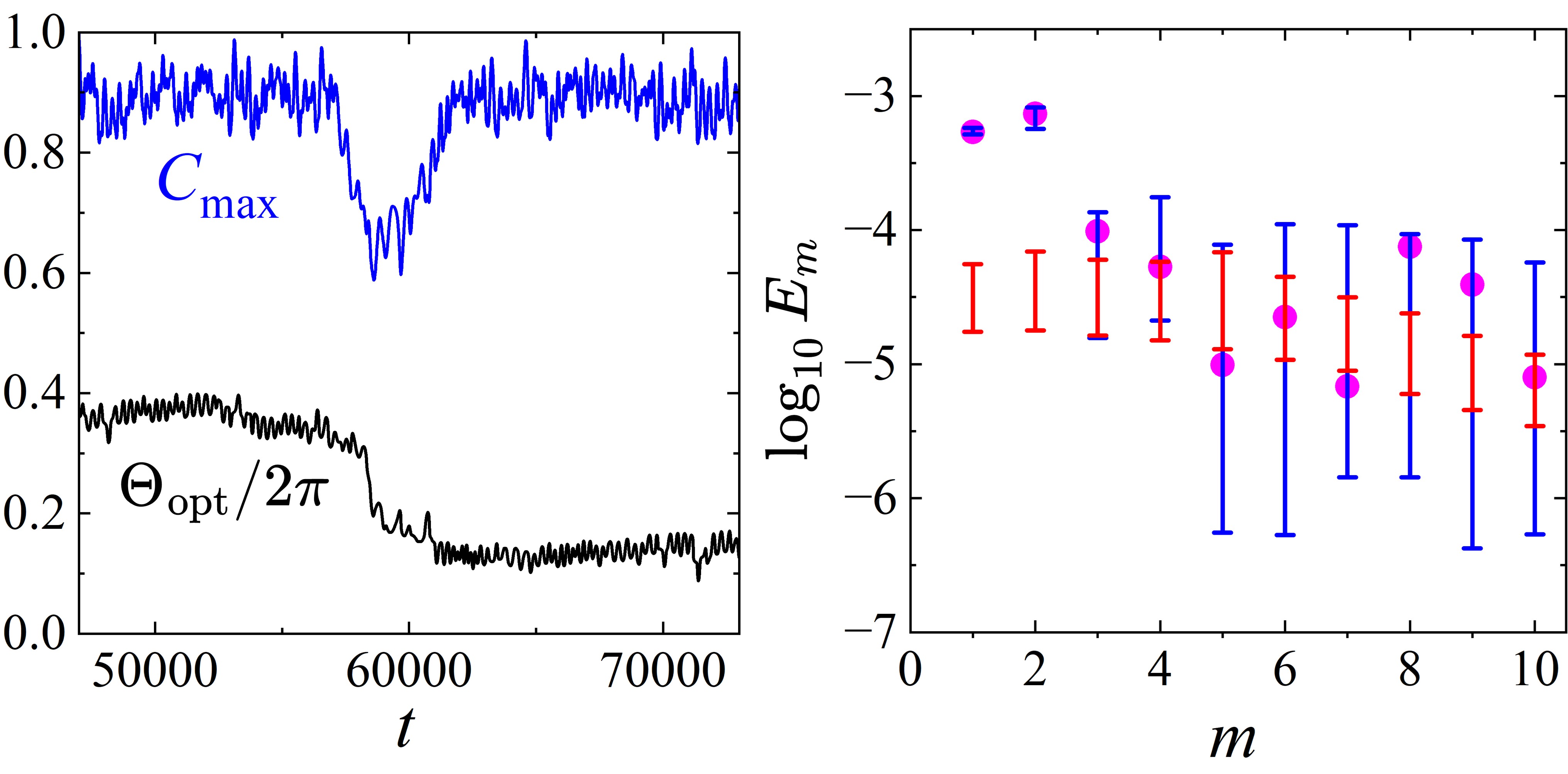}
    \put(-265,115){(a)}
     \put(-125,115){(b)}
    \caption{Comparison of the AC state with the asymmetric ECS shown in Fig.~\ref{fig.sfd}b. (a) Measurement of the correlation and angle defined by Eqs. (\ref{Cmax}) and (\ref{ThetaOpt}). (b) Energy spectrum. The error bars indicate the temporal minimum and maximum values recorded in the DNS (blue: AC; red: RT). The magenta points are obtained from the ECS.
    %
 }
    \label{fig:SpeCor}
\end{figure}
\begin{figure*}
    \centering
    \label{fig.EdgeAPDF}
    \includegraphics[height=6.cm]{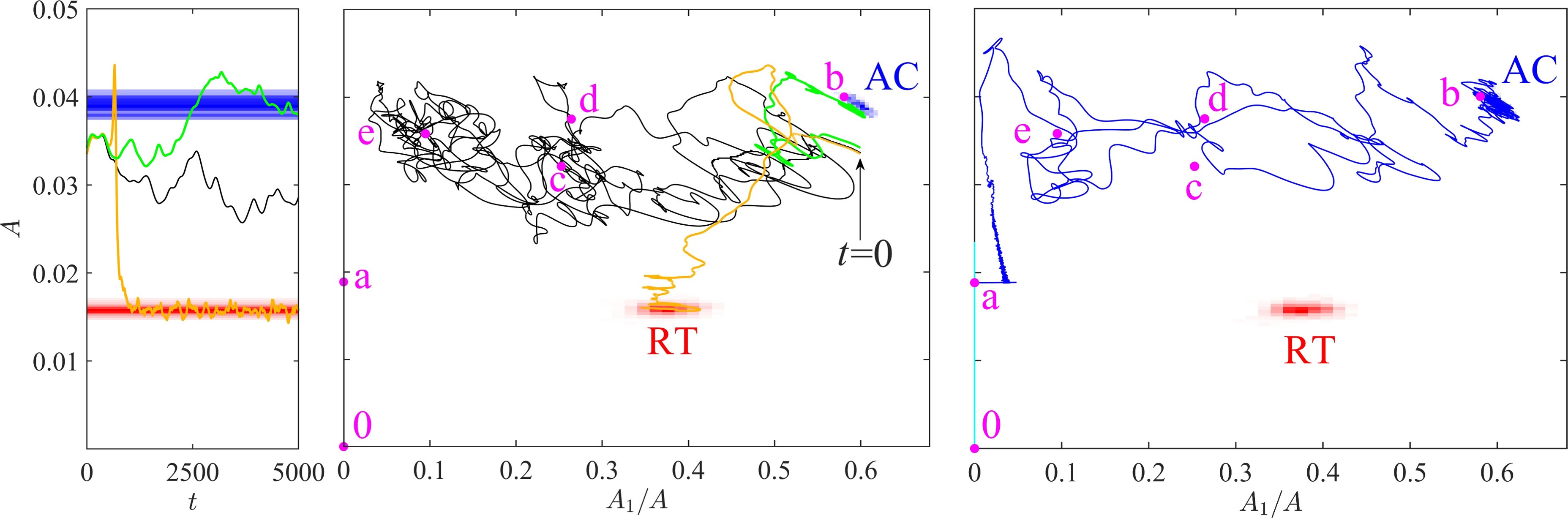}
     \put(-518,163){(a)}
     \put(-417,163){(b)}
     \put(-208,163){(c)}
    \caption{Transition to the attractors. (a) DNS results obtained using the initial condition (\ref{iniedge}). The green, yellow and black curves correspond to $\beta=0.125,0.144,$ and 0.14, respectively. The blue and red bands show the probability density functions of the statistically converged AC and RT states, respectively.  
    (b) Phase-space representation of the DNS results shown in (a). Here $A_1=E_1^{1/2}$, where $E_1$ is defined in (\ref{energy}). Steady states are marked by magenta dots; labels a--e correspond to those in Fig.~\ref{fig.sfd}, and 0 denotes the base state. The AC and RT states are represented by their probability densities. (c) Phase-space representation of the results shown in Fig.~\ref{fig.sixfoldDNS}. 
    }
    \label{fig:Edge}
\end{figure*}

Even without imposing the fold symmetry, 
the sixfold state can be accurately computed by using the selective frequency damping method (SFD, see \cite{aakervik2006}). 
The method is based on DNS augmented with an artificial forcing term that vanishes once the flow reaches a steady state. 

Note that the use of sixfold symmetry in the two-step DNS is intended to demonstrate a concrete procedure for generating the AC state. Imposing $m$-fold symmetry with smaller values of $m$ tends to produce a more complicated transition process, as shown in the End Matter.


The unit-cell symmetry is preserved throughout the evolution of the AC state (see Fig.~\ref{fig:3Dplot}b).
This motivates us to seed a snapshot of the AC state into the SFD while imposing (\ref{UCS}). 
The SFD successfully converges to another unstable steady state that does not exhibit azimuthal fold symmetry. 
The resultant flow field (Fig.~\ref{fig.sfd}b) is reminiscent of that shown in Fig.~\ref{fig:3Dplot}b, suggesting that this steady state constitutes the ECS underpinning the AC state (see the magenta dot-dashed line in Fig.~\ref{fig.sixfoldDNS} also). 
%
A useful measure of the relationship between the two flows is the correlation 
\begin{eqnarray}
C(\Theta,t)=\frac{\langle W_{AC}W_{\Theta}\rangle-\langle W_{AC}\rangle \langle W_{\Theta}\rangle}{[\langle W_{AC}^2\rangle-\langle W_{AC}\rangle^2]^{1/2}[\langle W_{\Theta}^2\rangle-\langle W_{\Theta}\rangle^2]^{1/2}}
\end{eqnarray}
of 
their $z$-averaged axial velocity, $W=L^{-1}\int^L_0(w-\overline{w})dz$, 
where $W_{AC}(r,\theta,t)$ is taken from the AC state and $W_{\Theta}(r,\theta+\Theta)$ from the ECS 
after an azimuthal rotation by $\Theta$. The angle brackets denote an average over the disk of radius $1-\delta$. The blue curve in Fig.~\ref{fig:SpeCor}a shows that the phase-optimized correlation 
\begin{eqnarray}
C_{\text{max}}(t)=\max_{\Theta\in [0,2\pi]}C(\Theta,t)\label{Cmax}
\end{eqnarray}
is close to unity, except over the interval $t\in[55\,000, 65\,000]$, during which a sudden burst is observed in Fig.~\ref{fig.sixfoldDNS}. 
In view of the optimal angle 
\begin{eqnarray}
\Theta_{\text{opt}}(t)=\argmax_{\Theta\in [0,2\pi]}C(\Theta,t),\label{ThetaOpt}
\end{eqnarray}
the burst shifts the azimuthal phase of the AC state. The small oscillations in the signal before and after the burst are due to fluctuations of the near wall low speed streaks (dark-colored regions in the heat map of Fig.~\ref{fig:3Dplot}b).

As depicted in Fig.~\ref{fig:SpeCor}b, the modal energies of the AC state are dominated by the $m=1$ and 2 modes (blue error bars), which are excellently approximated by those of the ECS (magenta circles). 
No such peaks are observed in the RT state (red error bars).
The AC data in Fig.~\ref{fig:SpeCor}b and the subsequent statistical analysis are collected over $t\in [70\,000,90\,000]$, 
 after the burst. 
Feeding the signal $A(t)$ from the AC state into the methods of \cite{guckenheimer1983} and \cite{rosenstein1993} yields an attractor dimension of $\approx2.6$  and a leading Lyapunov exponent of $\approx0.02$ 
; these values contrast clearly with those 
for the RT state, 5.6 and 0.06, respectively.



We now turn our attention to the transition between the AC and RT states, which is examined by DNS using a family of initial conditions parametrized by $\beta \in [0,1]$:
\begin{eqnarray}
\bm{u}=\beta \bm{u}_{\mathrm{RT}}+(1-\beta)\bm{u}_{\mathrm{AC}}.\label{iniedge}
\end{eqnarray}
Here, $\bm{u}_{\mathrm{RT}}$ and $\bm{u}_{\mathrm{AC}}$ are snapshots taken from the RT and AC states, respectively. 
Physically, $\beta$ can be interpreted as the amplitude of the long-wavelength component that does not satisfy (\ref{UCS}). 
If $\beta$ is sufficiently close to unity, the time integration should converge to the RT state, whereas sufficiently small $\beta$ should lead to the AC state. 
Systematic exploration of intermediate values of $\beta$ therefore provides a means to study the transition pathway between these states. In the shear-flow literature, this approach is commonly referred to as edge tracking \cite{itano2001,skufca2006}.
Our DNS results suggest that $\beta<0.125$ and $\beta>0.144$ settle into the AC and RT states, respectively; Fig.~\ref{fig:Edge}a shows representative trajectories with $\beta=0.125$ (green line) and $\beta=0.144$ (yellow line). 
In edge-tracking studies of shear flows, the critical value of $\beta$ is typically located by a bisection. In the present case, however, this approach is difficult to apply because, as $\beta$ approaches the critical value, the trajectory behaves chaotically without reaching either the RT or the AC state. 
An example of such a trajectory is the black curve ($\beta=0.14$).

The transition process is more clearly summarized in the phase-space diagram shown in Fig.~\ref{fig:Edge}b. 
The horizontal axis represents the relative magnitude of the $m=1$ mode in the flow field. As expected, the AC state is located at the far right of the figure, with the asymmetric ECS (labeled by b) lying inside.
The aforementioned trajectory computed with $\beta=0.14$ (black curve) exhibits wild oscillations that persist beyond $t=50\,000$. 
Surprisingly, the unit-cell symmetry is very well preserved during this long-lived metastable state, although the associated mean-flow structure changes drastically. 
We therefore again applied SFD with (\ref{UCS}) from several snapshots and obtained the ECSs shown in Fig.~\ref{fig:Edge} (labels c--e). Mapping them onto the phase space reveals that the chaotic trajectory wanders between ECSs in a pinball-like manner. 

Fig.~\ref{fig:Edge}c shows the phase-space plot of the transition process observed in Fig.~\ref{fig.sixfoldDNS}. 
During the transition from the sixfold state to the AC state, the trajectory lingers near a sequence of ECSs, which explains why the transition takes such a long time.
In general, finding ECSs on the boundary of the basin of attraction is of considerable interest since in dynamical systems theory, unstable solutions are often used to control chaotic dynamics \cite{Ott1990}. 

Controlling the flow towards the AC state is worthwhile because it achieves a much higher flow rate than the RT state at the same driving force. This can be quantified by the friction factor
$f=2|Q|/(\int^R_0\overline{w}\,r\cd r)^2$, which gives $f=0.0261$ for the AC state and $f=0.106$ for the RT state. Moreover, the asymmetric mean flow should result in distinct particle and/or scalar transport properties, and thus the implications of our study extend from engineering applications to biological systems.

In summary, we have shown that wall undulation can give rise to an anomalous stable chaotic state (AC) in addition to the classical turbulent attractor (RT). 
The AC can be reached via two distinct routes: (i) by introducing a small perturbation to the axisymmetric base state, and (ii) by suppressing the long-wavelength components of the RT state. 
The origin of the peculiar asymmetric cross-sectional flow in the AC state is revealed by identifying an ECS with the same characteristic. 
The  corrugation also produces ECSs that reorganize the phase-space structure, creating transition pathways that are absent in smooth-pipe flow.

The spontaneous generation of asymmetric flows, similar to that observed in our study, across a wide range of symmetric fluid systems has puzzled researchers, as recently reviewed by \cite{williams2025}. 
A general difficulty is determining whether the observed asymmetry arises from an intrinsic mechanism of the flow or from slight asymmetries in the experimental/numerical setup.
The strategy adopted in this paper\,---\,identifying key ECSs using SFD\,---\,provides a novel framework for obtaining convincing evidence in support of the former scenario.

\begin{figure}
    \centering
    \includegraphics[width=0.9\linewidth]{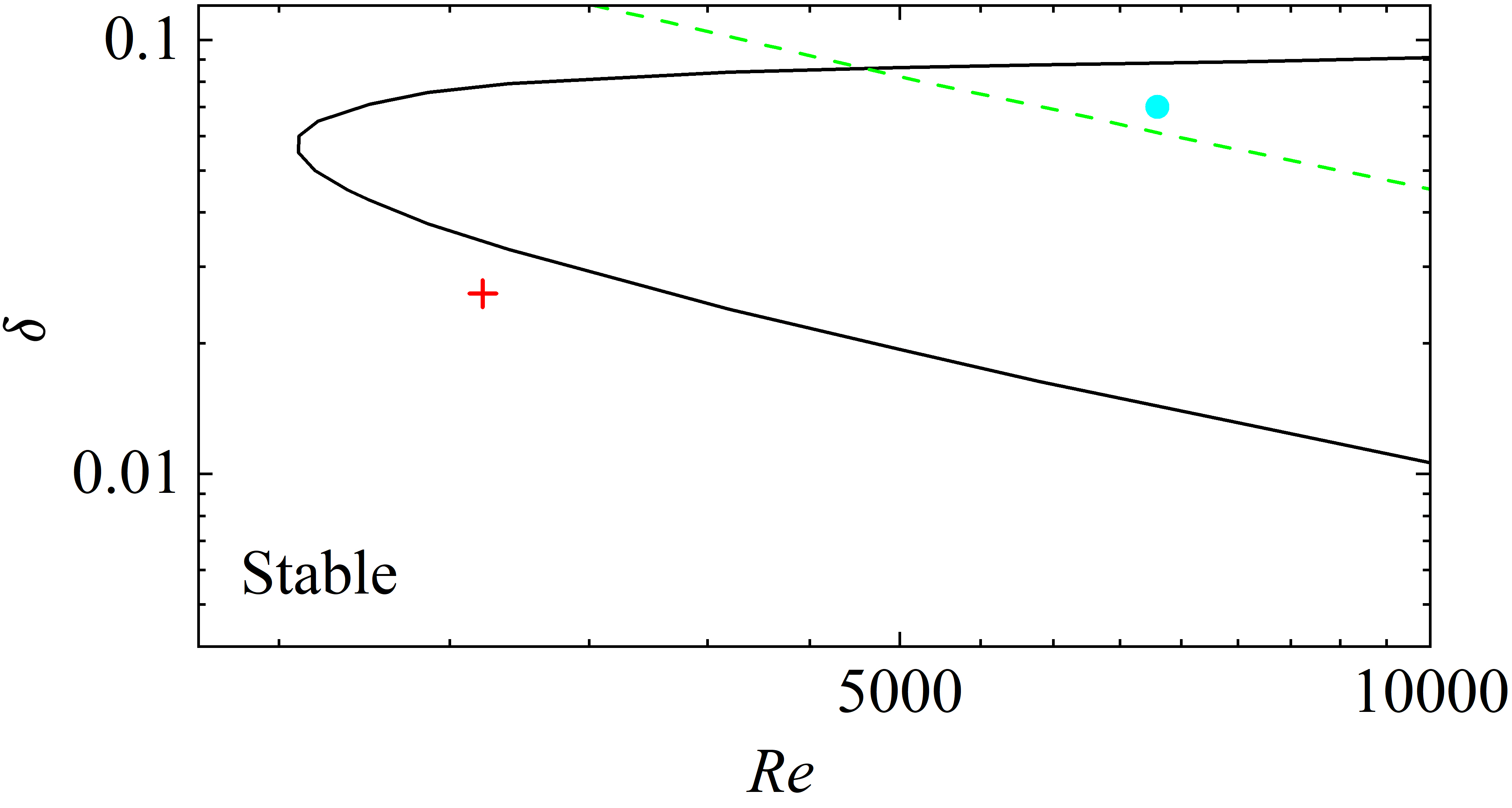}
    \caption{
    Linear stability of the axisymmetric base flow.
    The black solid curve is the neutral curve for the non-axisymmetric instability ($L=1$).
    The green dashed curve is the axisymmetric stability boundary reported in \cite{cotrell2008}.  
The red cross at $(Re,\delta)=(2900,0.026)$ represents a parameter set studied in \cite{tao2009}.
    The cyan circle represents the parameters used in the main text. 
    }
    \label{fig:LSA}
\end{figure}

Future studies should investigate the parameter dependence of the transition in the $Re$--$\delta$ parameter plane (see Fig.~\ref{fig:LSA} in the End Matter). 
The limit of small $\delta$ corresponds to smooth pipes.  
In this limit, an asymmetric unstable traveling wave ECS is known to exist  \cite{pringle2007}. However, the physical mechanisms underlying conventional traveling wave ECSs and our steady ECSs are distinct. 
The former ECSs are self-sustained through the mutual interaction between streaks and waves in the bulk region \cite{waleffe1997}. On the other hand, the latter ECSs are supported by near-wall waves. 
%
%
%
The ECS reported by \cite{pringle2007} does not appear to form a building block of a chaotic attractor. Accordingly, strongly asymmetric mean flows have not been observed in DNS or experiments in smooth pipes. 
Furthermore, at $\delta=0$, puffs  \cite{avila2013,mullin2011, avila2023} play a major role in transition, while the transition scenario in our case is dominated by axially periodic patterns.
%





In practical applications, pipe walls often possess much more complex textures and material properties than those considered here. Exploring the transition scenarios arising from the myriad of additional parameters in such configurations using the dynamical systems theory opens up a rich avenue for future research, and the present study represents a first step in this direction.

This research was supported by the Australian Research Council Discovery Project DP220103439. 
The authors gratefully acknowledge the computational resources provided by Monash eResearch capabilities, including M3 and NCI.

\bibliography{Reference}

\onecolumngrid
\clearpage
\begin{center}
  \textbf{End Matter}  
\end{center}

\twocolumngrid

\textit{Linear stability analysis ---} For fixed values of $Re$, $\delta$, and $L$, the axisymmetric base flow can be computed using DNS, after which its stability can be found by solving the linearized Navier--Stokes equations \cite{2011Stability,he2026streaky}. The black solid curve in Fig.~\ref{fig:LSA} represents the neutral curve, where the growth rate (i.e.\ the eigenvalue of the global stability problem) is zero.
The azimuthal wavenumber $m$ of the perturbations is optimized to maximize the leading growth rate.
However, owing to computational limitations, we set $L=1$, imposing (\ref{UCS}). 

The upper and lower neutral curves emerge at the critical point $(Re,\delta)=(2279.5,0.055)$.
Matched asymptotic expansions \cite{2021Poiseuille} revealed that the lower neutral curve follows the scaling law $\delta\propto Re^{-2/3}/(\ln Re)^{1/2}$, and that the most dangerous mode has threefold symmetry. 
The theoretically optimal  wavelength for triggering instability is $L\approx 1.48$, which is close to the value adopted in Fig.~\ref{fig:LSA}. We also performed the stability analysis with 12 modules in the stable region, but observed no  sign of subharmonic instability.


The instability described above arises through the so-called vortex instability mechanism \cite{floryan2003}, whereby stationary waves generated by the walls induce the growth of non-axisymmetric streaky flow. 
The existence of axisymmetric instabilities has also been reported in \cite{cotrell2008}. 
This type of instability requires larger values of $Re$ and $\delta$ than those required for the streak type instabilities, as shown by the green dashed curve in Fig.~\ref{fig:LSA}.  
Note that this curve was obtained using spatial Floquet stability analysis. If the unit-cell symmetry (\ref{UCS}) is imposed, no instability is observed within the plotted range.

In addition, the possibility of a helical traveling-wave instability is suggested by \cite{tao2009}. 
When $L=27.32$, the red cross in Fig.~\ref{fig:LSA} lies near the centre of the predicted unstable region. 
However, our linear stability analysis using the same $L$ was unable to reproduce the instability. 
This discrepancy appears to arise from inaccuracies in the model used by \cite{tao2009} to estimate the base flow modification induced by wall undulation.


\textit{Two-step DNS with fivefold symmetry ---}
Fig.~\ref{fig:7e3N5E}a shows the results of the two-step DNS, similar to those in Fig.~\ref{fig.sixfoldDNS}, but with fivefold symmetry imposed during step (i). The symmetry constraint on the fluid motion is not strong enough to produce a stable steady state. The results of step (ii) are thus sensitive to both the timing of symmetry removal and the small (with $O(10^{-4})$ amplitude) perturbations introduced at the beginning of the step. 
Only two typical trajectories are shown, with their phase space representation presented in Fig.~\ref{fig:7e3N5E}b. Before reaching the final state, the trajectory wanders around the ECS, similar to that shown in Fig.~\ref{fig:Edge}c. 
The statistical properties of the converged AC and RT states obtained here are identical, to within the reported numerical accuracy, to those obtained using sixfold symmetry.




\begin{figure}
    \centering
    \label{fig:7e3N5E}
    \includegraphics[width=0.9\linewidth]{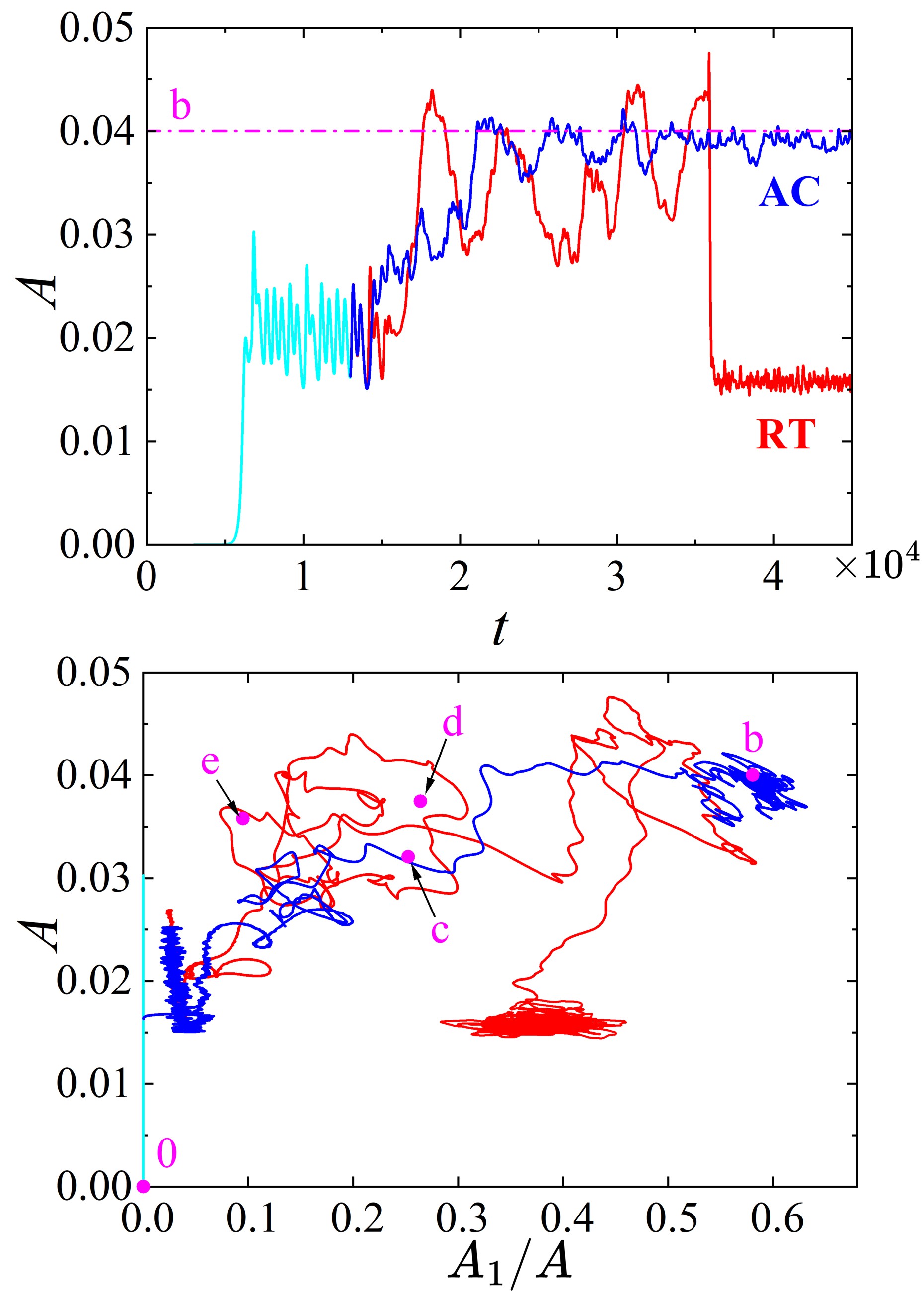}
     \put(-230,300){(a)}
      \put(-230,145){(b)}
    \caption{The two-step DNS using fivefold symmetry. The red and blue curves show the step (ii) results converging to the RT and AC states, respectively. Panels (a) and (b) are presented in formats similar to those of Figs.~\ref{fig.sixfoldDNS} and \ref{fig:Edge}c, respectively.
    }
    \label{fig:7e3N5E}
\end{figure}



\end{document}